\documentclass{optica-article}

\journal{opticajournal}
\articletype{Research Article}

\usepackage{amsmath,bm}
\usepackage{booktabs}
\usepackage{graphicx}
\usepackage{placeins}
\usepackage{tikz}
\usetikzlibrary{arrows.meta,decorations.pathreplacing}

\usepackage{pgfplots,pgfplotstable}
\usepgfplotslibrary{groupplots,fillbetween}
\usetikzlibrary{shapes.geometric}
\pgfplotsset{compat=1.18}

\usepackage{xcolor}
\usepackage{lineno}

\begin{document}

\title{Photon-correlation nanoscopy with multicore fibre bundles}

\author{Ayo Fadahunsi,\authormark{1,*} Oliver Kirkpatrick,\authormark{2,3} Qiang Sun,\authormark{2} Shuo Li,\authormark{2} Bill Moran,\authormark{4} Allison N. Kealy,\authormark{5} and Andrew D. Greentree\authormark{2}}

\address{\authormark{1} Department of Physics, Swansea University, Swansea, United Kingdom \\
\authormark{2} School of Science, RMIT University, Melbourne, Australia\\
\authormark{3} School of Engineering, University of Birmingham, Birmingham, United Kingdom\\
\authormark{4} Department of Electrical and Electronic Engineering, University of Melbourne, Melbourne, Australia\\
\authormark{5} Innovative Planet Research Institute, Swinburne University of Technology, Hawthorn, VIC 3122, Australia}

\email{\authormark{*}ayo.f1@icloud.com}

\begin{abstract*}
Photon-correlation nanoscopy exploits photon arrival statistics to
localise emitters within a diffraction-limited spot. In a multicore
fibre imager, parallel spatial sampling raises the question of
allocating detectors to additional cores or to Hanbury Brown and Twiss
(HBT) measurements on existing cores. We examine this trade-off for
two unresolved single-photon emitters using seven- and nineteen-core
bundles. We identify ambiguities in the individual core click rates
and show how same-core (HBT) and cross-core coincidences resolve them.
A pulse-synchronous array with one threshold (click/no-click) detector
per core records cross-core coincidences directly. Joint fits retaining them give
approximately inverse-square-root scaling of the localisation width
with photon budget.
For an ensemble of 1000 configurations at matched excitation
exposure, increasing the bundle from seven to nineteen threshold-detected
cores reduces the geometric-mean localisation width by approximately
56--60\% across the simulated photon budgets. At the largest budget,
equipping all cores with HBT reduces the width by 5.0\% for seven cores
and 1.7\% for nineteen cores, relative to their respective
threshold-only layouts.
The value of additional spatial and correlation detectors in a
multicore fibre imager therefore depends on the coincidence information
available from the existing detector array.
\end{abstract*}

\section{Introduction}

Optical nanoscopy exceeds the conventional diffraction limit, often
at the cost of illumination dose, acquisition time, fluorophore
requirements or complexity~\cite{sigal2018visualizing,hemmer2012universal,
icha2017phototoxicity,tinevez2012quantitative}. Photon-correlation
microscopy exploits statistics discarded in conventional intensity
detection to provide a far-field-compatible superresolution technique~\cite{hell1995multiphoton,schwartz2012improved,
schwartz2013superresolution,gattomonticone2014beating,cui2013quantum,
classen2017superresolving,israel2017quantum,tenne2019super}.

A Hanbury Brown and Twiss (HBT) measurement underpins
photon-correlation microscopy by splitting a spatial channel
between two single-photon detectors to measure the second-order
correlation $g^{(2)}(0)$~\cite{brown1956correlation,israel2017quantum,
lubin2019quantum}. Antibunching correlations reveal sub-diffraction
structure, emitter number and relative emitter brightnesses
~\cite{schwartz2013superresolution,israel2017quantum,worboys2020,li2024localising}.
Each HBT module requires an additional detector on an existing
spatial channel. The benefit of that detector depends on the information
available from other channels~\cite{vasquezlozano2025quantifying}.

Image-scanning microscopy and fibre bundles sample the image plane
on multiple detector channels~\cite{muller2010ism,huff2015airyscan,
azuma2015sora,castello2019spadism,shin2017compressive,herman2020time}.
Israel \emph{et al.} used correlations in a fibre-bundle camera to
identify intervals with one active emitter for intensity-based
localisation~\cite{israel2017quantum}. Tenne \emph{et al.} used
pulse-resolved detector-pair correlations in scanning microscopy
~\cite{tenne2019super,lubin2019quantum}. Widefield SPAD arrays enable
spatially multiplexed correlations for superresolution and local
point-spread-function estimation~\cite{elmalem2025multiplexed,
elmalem2026aberration}. Related array methods include
Refs.~\cite{rossman2021csparcom,lubin2022photon}.

These studies motivate a direct comparison of the benefits
of additional spatial sampling and same-core correlations when
cross-core coincidences are accessible. We address this question
for two unresolved emitters of unknown relative brightness using
a stationary multicore bundle. Resolving
the closest remaining pair is a fundamental subproblem of
multi-emitter localisation. In few-emitter correlation microscopy,
the final crossover to inverse-square-root localisation scaling
depends on the minimum emitter separation~\cite{Vasquez-Lozano_2024}.
We distinguish between per-core (marginal) readout, which retains
individual core outcome counts including any same-core HBT
coincidences, and joint pulse-resolved readout, which additionally
retains the identities of coincident cores. We establish placement
rules for resolving ambiguities and quantify the finite-count benefit
of HBT under these two readout modalities.

\section{Imaging setup}

\subsection{Multicore fibre and detector layouts}

\begin{figure}[!tb]
\centering
\begingroup
\makeatletter
\newcommand{\figOneIfInList}[4]{%
  \def\foundflag{0}%
  \edef\checkitem{#1}%
  \@for\xx:=#2\do{%
    \edef\temp{\xx}%
    \ifx\temp\checkitem
      \def\foundflag{1}%
    \fi
  }%
  \ifnum\foundflag=1 #3\else #4\fi
}
\makeatother
\resizebox{.98\linewidth}{!}{%
\begin{tikzpicture}[x=1cm,y=1cm,line cap=round,line join=round]
\definecolor{corefill}{RGB}{199,216,230}
\definecolor{coreedge}{RGB}{170,176,182}
\definecolor{symbcol}{RGB}{5,28,45}
\def\coreradius{0.33}
\def\bundlescale{0.58}

\def\coordsinner{
0/0/0,1/-0.5/-0.866,2/0.5/-0.866,3/1/0,
4/0.5/0.866,5/-0.5/0.866,6/-1/0}
\def\coordsouter{
7/-1/-1.732,8/0/-1.732,9/1/-1.732,10/1.5/-0.866,
11/2/0,12/1.5/0.866,13/1/1.732,14/0/1.732,
15/-1/1.732,16/-1.5/0.866,17/-2/0,18/-1.5/-0.866}

\newcommand{\figOnedrawcore}[4]{%
  \filldraw[fill=corefill,draw=coreedge,line width=0.7pt] (#1,#2) circle (\coreradius);
  \figOneIfInList{#3}{#4}
    {\node[text=symbcol,font=\bfseries\fontsize{12}{12}\selectfont,
       inner sep=0pt,outer sep=0pt] at (#1,#2) {$+$};}
    {\fill[symbcol] (#1,#2) circle (0.07);}
}

\newcommand{\figOnebundlepanel}[4]{%
  \begin{scope}[shift={(#1,#2)}]
  \begin{scope}[scale=\bundlescale]
    \foreach \i/\x/\y in \coordsinner {
      \figOnedrawcore{\x}{\y}{\i}{#4}
    }
    \def\paneltype{#3}
    \def\nineteen{19}
    \ifx\paneltype\nineteen
      \foreach \i/\x/\y in \coordsouter {
        \figOnedrawcore{\x}{\y}{\i}{#4}
      }
    \fi
  \end{scope}
  \end{scope}
}

\foreach \x/\heading in {0/Threshold only,3.05/Central HBT,6.10/3 HBT,
                         9.15/4 HBT,12.20/All HBT}
  \node[font=\small] at (\x,3.48) {\heading};
\node[font=\small,anchor=east] at (-1.55,2.35) {7 cores};
\node[font=\small,anchor=east] at (-1.55,0.15) {19 cores};

\figOnebundlepanel{0.00}{2.35}{7}{}
\figOnebundlepanel{3.05}{2.35}{7}{0}
\figOnebundlepanel{6.10}{2.35}{7}{1,3,5}
\figOnebundlepanel{9.15}{2.35}{7}{0,1,3,5}
\figOnebundlepanel{12.20}{2.35}{7}{0,1,2,3,4,5,6}
\draw[black!18,line width=0.35pt] (-1.40,1.49)--(13.60,1.49);
\figOnebundlepanel{0.00}{0.15}{19}{}
\figOnebundlepanel{3.05}{0.15}{19}{0}
\figOnebundlepanel{6.10}{0.15}{19}{1,3,5}
\figOnebundlepanel{9.15}{0.15}{19}{0,1,3,5}
\figOnebundlepanel{12.20}{0.15}{19}{0,1,2,3,4,5,6,7,8,9,10,11,12,13,14,15,16,17,18}

\begin{scope}[shift={(-1.85,-1.57)}]
  \draw[->,black!65,line width=0.55pt] (0,0)--(.87,0)
    node[right,font=\small,inner sep=1pt] {$x$};
  \draw[->,black!65,line width=0.55pt] (0,0)--(0,.69)
    node[above,font=\small,inner sep=1pt] {$y$};
  \draw[->,symbcol,line width=0.8pt] (0,0)--({.76*cos(60)},{.76*sin(60)})
    node[above right,font=\small,inner sep=1pt] {$\mathbf e_3$};
  \draw[->,black,line width=0.55pt] (.30,0)
    arc[start angle=0,end angle=60,radius=.30];
  \node[font=\small,inner sep=0pt] at (.56,.20) {$\phi_3$};
\end{scope}

\begin{scope}[shift={(6.10,-1.52)}]
  \draw[<->,line width=0.6pt] (-3.20,0)--(-2.62,0);
  \node[font=\small] at (-2.91,-0.27) {$1\sigma$};
  \filldraw[fill=corefill,draw=coreedge,line width=0.7pt] (-1.45,0) circle (0.1914);
  \fill[symbcol] (-1.45,0) circle (0.0406);
  \node[anchor=west,font=\small] at (-1.12,0) {threshold only};
  \filldraw[fill=corefill,draw=coreedge,line width=0.7pt] (1.45,0) circle (0.1914);
  \node[text=symbcol,font=\bfseries\fontsize{12}{12}\selectfont,
        inner sep=0pt,outer sep=0pt] at (1.45,0) {$+$};
  \node[anchor=west,font=\small] at (1.78,0) {HBT readout};
\end{scope}
\end{tikzpicture}%
}
\endgroup
\caption{Ten layouts for seven- and nineteen-core hexagonal bundles.
Dots denote single threshold detectors and plus signs denote HBT readout
(two threshold detectors). The core spacing is $d_c=\sigma$. The inset
shows the angle $\phi_j$ for $j=3$.}
\label{fig:bundle-configurations}
\end{figure}
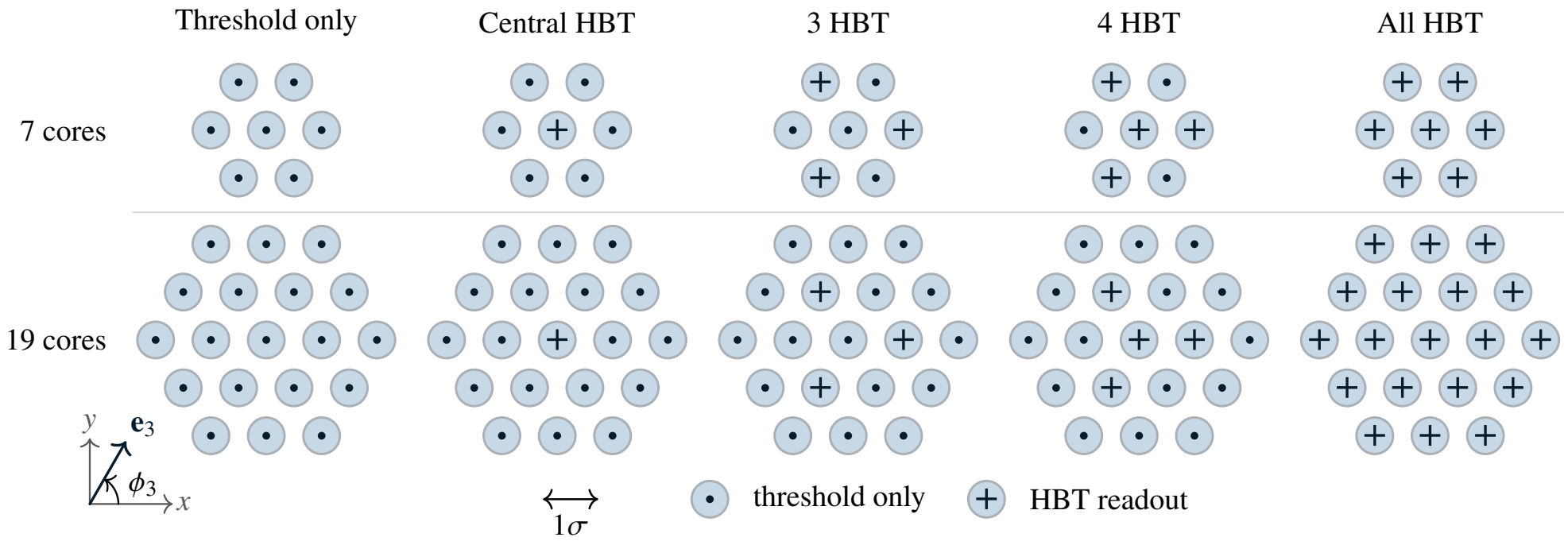

A hexagonal bundle with $n$ rings contains a number of cores
$N_c=1+3n(n+1)$, yielding seven cores for $n=1$ and nineteen for $n=2$. We label the
rings by $s=0,\ldots,n$, with $s=0$ denoting the central core.
We define the unit vectors $\mathbf e_j=(\cos\phi_j,\sin\phi_j)$,
where $\phi_j=(j-2)\pi/3$ is measured anticlockwise from the positive
$x$ axis. Numbering anticlockwise from each ring's lower-left vertex
gives the core positions
\begin{equation}
\begin{aligned}
\mathbf R_k &= d_c\big[(s-\ell)\mathbf e_j+\ell\mathbf e_{j+1}\big],\qquad
k = b_s+3s(s-1)+js+\ell,
\end{aligned}
\label{eq:core-centres}
\end{equation}
where $b_s=\min(1,s)$, $j=0,\ldots,5b_s$ indexes the side of the ring, $d_c$ is the core spacing and
$\ell=0,\ldots,s-b_s$ counts the steps along that side. Figure~\ref{fig:bundle-configurations} shows the layouts considered here.
Single HBT readout uses $k=0$, three HBT modules use alternating
first-ring sites $k=1,3,5$, and four modules add core $0$.
Each emitted photon can be detected in at most one core.

\subsection{Two-emitter system and optical coupling}

For two independent ideal single-photon emitters at
$\mathbf r_i=(x_i,y_i)$, let $P_{0,i}$ be the emission probability per
excitation cycle. Define the relative brightness and parameters by
\begin{linenomath}
\begin{align}
\alpha&=\frac{P_{0,2}}{P_{0,1}},\qquad 0<\alpha\leq1,\\
\bm\theta&=(x_1,y_1,x_2,y_2,\alpha).
\end{align}
\end{linenomath}
Conditional on emission from emitter $i$, the collection probability
in core $k$ follows the squared overlap
\begin{equation}
C_{ik}\propto
\left|\int u_k^*(\mathbf r)\psi_i(\mathbf r)\,
\mathrm d^2\mathbf r\right|^2,
\label{eq:core-overlap}
\end{equation}
where $\psi_i$ and $u_k$ are the image-plane emitter field and
core mode, respectively. Let $\eta_k$ be the channel transmission and detection
efficiency. Approximating the Airy central lobe and core modes by
Gaussians gives the detected-photon probability and coupling,
\begin{linenomath}
\begin{align}
P_{ik}&=P_{0,i}\eta_k C_{ik},\label{eq:detected-core-probability}\\
C_{ik}&\simeq C_0
\exp\!\left[-\frac{\lVert\mathbf R_k-\mathbf r_i\rVert^2}{2\sigma^2}
\right],\label{eq:gaussian-core-coupling}
\end{align}
\end{linenomath}
where $\sigma$ is the effective optical response width
~\cite{Zhang2007Gaussian,stallinga2010accuracy}. Throughout this work we choose the nearest-neighbour
core spacing to equal the effective optical response
width, $d_{\mathrm c}=\sigma$.  The on-axis coupling
$C_0$ is chosen so that $\sum_k C_{ik}\leq1$ throughout the simulated
emitter region. Including failure to
emit and detection losses, the probability of no detected photon from
emitter $i$ is
\begin{equation}
P_{i\emptyset}=1-\sum_{k=0}^{N_c-1}P_{ik}.
\label{eq:no-detection-probability}
\end{equation}

\section{Measurement model and localisation}

\subsection{Photon-arrival statistics}

A single excitation cycle yields at most two detected photons across
the bundle. Let $T$ denote the probabilities for their allocation
among the cores, as listed in Table~\ref{tab:photon-arrivals}.

\begin{table}[htbp]
\centering
\caption{Mutually exclusive detected-photon outcomes across the bundle
in one excitation cycle.}
\label{tab:photon-arrivals}
\begin{tabular}{@{}c p{0.38\linewidth} l@{}}
\toprule
Total captured photons & Distribution across cores & Probability\\
\midrule
0 & No photons in any core &
$T_{\emptyset\emptyset}=P_{1\emptyset}P_{2\emptyset}$\\
1 & One photon in core $k$ &
$T_{\emptyset k}=P_{1k}P_{2\emptyset}+P_{1\emptyset}P_{2k}$\\
2 & Both photons in core $k$ &
$T_{kk}=P_{1k}P_{2k}$\\
2 & One photon in each of cores $k$ and $l$, with $k<l$ &
$T_{kl}=P_{1k}P_{2l}+P_{1l}P_{2k}$\\
\bottomrule
\end{tabular}
\end{table}

The unordered two-core event satisfies $T_{kl}=T_{lk}$. Counting each
event once gives
\begin{equation}
T_{\emptyset\emptyset}+\sum_{k=0}^{N_c-1}T_{\emptyset k}
+\sum_{k=0}^{N_c-1}T_{kk}+\sum_{k<l}T_{kl}=1.
\label{eq:T-normalisation}
\end{equation}
A same-core two-photon event contributes twice to the photon number
and once to the threshold-click count. Thus
\begin{linenomath}
\begin{align}
\bar n_k\equiv\langle n_k\rangle
&=T_{\emptyset k}+\sum_{l\neq k}T_{kl}+2T_{kk}
=P_{1k}+P_{2k},\label{eq:mean-core-photon-number}\\
q^{(\mathrm{th})}_k
&=T_{\emptyset k}+\sum_{l\neq k}T_{kl}+T_{kk}
=P_{1k}+P_{2k}-P_{1k}P_{2k}.\label{eq:threshold-click-probability}
\end{align}
\end{linenomath}
The quadratic term cancels in the photon-number mean and remains in
the threshold-click and coincidence statistics.
For the unnormalised zero-delay second-order correlation matrix,
the two-emitter model gives
\begin{linenomath}
\begin{align}
G^{(2)}_{kl}(0)&=\left\langle n_k(n_l-\delta_{kl})\right\rangle,
\label{eq:G2-definition}\\
G^{(2)}_{kl}(0)&=\begin{cases}
T_{kl},& k\neq l,\\
2T_{kk},& k=l.
\end{cases}\label{eq:G2-from-T}
\end{align}
\end{linenomath}
Coincidences between distinct cores are accessible by assigning
clicks to excitation pulses. Same-core correlations require resolving
two arrivals at a core. An ideal 50:50 HBT splitter yields a same-core
coincidence with probability $T_{kk}/2$. With
$g^{(2)}_{kl}(0)=G^{(2)}_{kl}(0)/(\bar n_k\bar n_l)$,
\begin{equation}
g^{(2)}_{kl}(0)=
\begin{cases}
\dfrac{P_{1k}P_{2l}+P_{1l}P_{2k}}
{(P_{1k}+P_{2k})(P_{1l}+P_{2l})}, & k\neq l,\\[1.2ex]
\dfrac{2P_{1k}P_{2k}}{(P_{1k}+P_{2k})^2}
=\dfrac{2\alpha_k^{\rm det}}{(1+\alpha_k^{\rm det})^2},& k=l,
\end{cases}
\label{eq:g2-matrix}
\end{equation}
where $\alpha_k^{\rm det}=P_{2k}/P_{1k}$.

\subsection{Pulse-resolved finite-count detector record}

\begin{figure}[!tbhp]
\centering
\begingroup
\resizebox{.95\linewidth}{!}{%
\begin{tikzpicture}[x=1.55cm,y=0.42cm,font=\small]
\tikzset{
  lane/.style={line width=0.35pt,draw=black!45},
  pulseguide/.style={line width=0.25pt,draw=black!25},
  eventbox/.style={draw=black!40,rounded corners=1.5pt,fill=black!3,
                   inner sep=2pt,minimum height=0.40cm,font=\small},
  note/.style={circle,draw=black,fill=black,inner sep=1.9pt},
  twotoone/.style={circle,draw=black,fill=black!30,inner sep=1.9pt}
}
\fill[blue!5] (0.5,6.5) rectangle (7.5,8.5);
\foreach \p in {1,...,7} {
  \draw[pulseguide] (\p,0.48)--(\p,8.55);
  \node at (\p,8.95) {\p};
}
\node[anchor=east] at (0.35,8.95) {Pulse};
\foreach \yy in {1,...,8}
  \draw[lane] (0.5,\yy)--(7.5,\yy);
\node[anchor=east] at (0.35,8) {$0_A$};
\node[anchor=east] at (0.35,7) {$0_B$};
\foreach \i/\yy in {1/6,2/5,3/4,4/3,5/2,6/1}
  \node[anchor=east] at (0.35,\yy) {core \i};
\node[anchor=east] at (0.35,0) {Event};

\node[eventbox] at (1,0) {$Q_{\emptyset}$};
\node[note] at (2,4) {};
\node[eventbox] at (2,0) {$Q_3$};
\node[note] at (3,8) {};
\node[note] at (3,5) {};
\node[eventbox] at (3,0) {$Q_{02}$};
\node[note] at (4,5) {};
\node[note] at (4,2) {};
\node[eventbox] at (4,0) {$Q_{25}$};
\node[note] at (5,8) {};
\node[note] at (5,7) {};
\node[eventbox] at (5,0) {$Q_{00}^{(\mathrm H)}$};
\node[twotoone] at (6,8) {};
\node[eventbox] at (6,0) {$Q_0$};
\node[twotoone] at (7,3) {};
\node[eventbox] at (7,0) {$Q_4$};
\end{tikzpicture}%
}
\endgroup
\caption{Pulse-resolved detector record for a seven-core bundle with HBT
on core $0$ (outputs $0_A$ and $0_B$). Columns show excitation cycles
and the corresponding coarse-grained event classes. Black dots denote
single-photon clicks and grey dots denote two-photon arrivals that
register one click.}
\label{fig:pulse-record}
\end{figure}
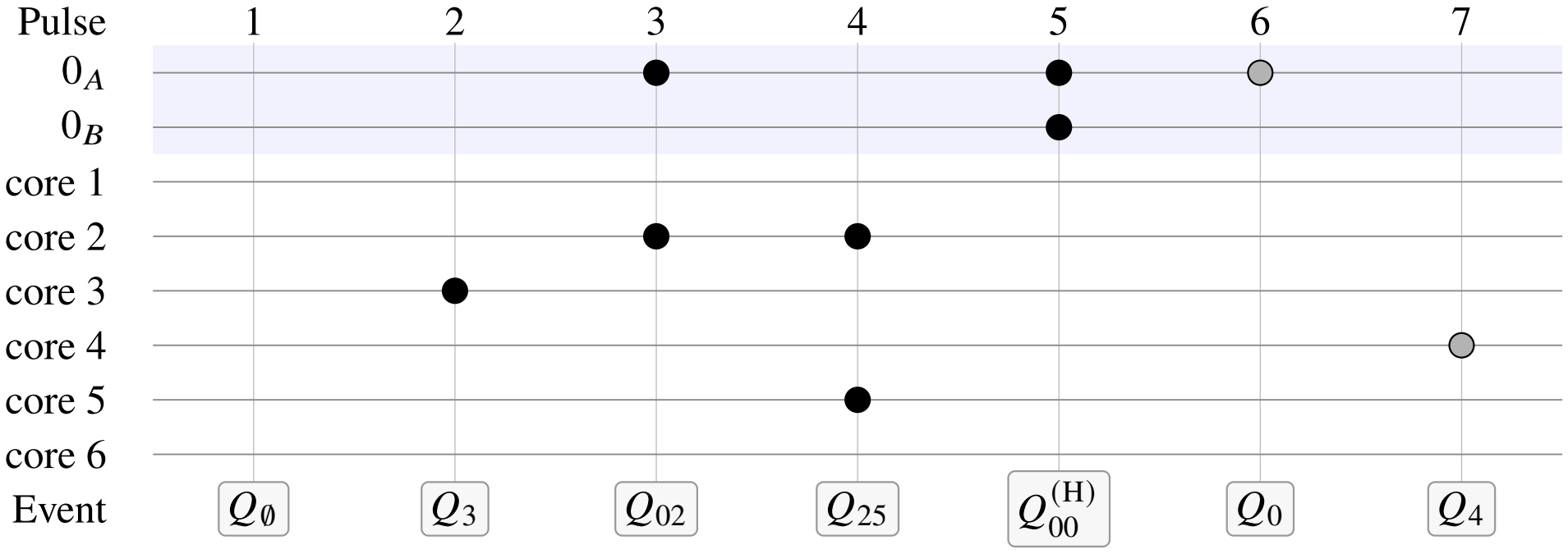

Let $\mathcal H$ be the set of HBT-enabled cores. For ideal 50:50
splitters, the arm identity of a single click carries no additional
spatial information. We therefore coarse-grain over this identity
(Fig.~\ref{fig:pulse-record}).

The probabilities of the four observable event classes are
\begin{equation}
\begin{alignedat}{2}
Q_{\emptyset}&=T_{\emptyset\emptyset},\qquad&
Q_{kl}&=T_{kl},\quad k<l,\\
Q_k&=T_{\emptyset k}+
\left(1-\tfrac12\mathbf{1}_{k\in\mathcal H}\right)T_{kk},\qquad&
Q_{kk}^{(\mathrm H)}&=\tfrac12 T_{kk},\quad k\in\mathcal H.
\end{alignedat}
\label{eq:observable-event-probabilities}
\end{equation}
Here $\mathbf{1}_{k\in\mathcal H}$ is one for HBT-enabled cores and zero
otherwise. Half of the same-core two-photon events in an HBT core
still produce one click. All such events give one click in a threshold
core. The classes are mutually exclusive and exhaustive. If
$N_e$ counts events of class $e$ over $n_{\mathrm{pulse}}$ pulses,
\begin{linenomath}
\begin{align}
Q_\emptyset+\sum_k Q_k+\sum_{k<l}Q_{kl}
+\sum_{k\in\mathcal H}Q_{kk}^{(\mathrm H)}&=1,
\label{eq:Q-normalisation}\\
(N_e)_e&\sim\operatorname{Multinomial}
[n_{\mathrm{pulse}};(Q_e(\bm\theta))_e].
\label{eq:global-multinomial}
\end{align}
\end{linenomath}
With $\mathcal K=\{0,\ldots,N_c-1\}$ and
$\mathcal H\subseteq\mathcal K$, the event space is
\begin{equation}
\mathcal E(N_c,\mathcal H)
=\{\emptyset\}\cup\mathcal K\cup
\{(k,l)\in\mathcal K^2:k<l\}\cup\{(k,k)_{\mathrm H}:k\in\mathcal H\}.
\label{eq:event-space}
\end{equation}
The joint fit in Sec.~\ref{sec:cross-core} retains this full histogram.
Related photon-number-based formulations are discussed in
Refs.~\cite{li2022counting,li2023estimation}.

\subsection{Marginal readout and composite likelihood}

For the marginal fit in Sec.~\ref{sec:finite-count}, we reduce
simulated joint counts to per-core marginals. Cross-core coincidences contribute one click to
each participating core. The resulting marginal counts are dependent
and the estimator uses only their totals.
Writing $q_k=q_k^{(\mathrm{th})}$ and $h_k=Q_{kk}^{(\mathrm H)}$, the
outcome probabilities $p_{ka}(\bm\theta)$ at core $k$ are
\begin{equation}
(p_{ka})_a =
\begin{cases}
(1-q_k,\,q_k), & k\notin\mathcal H,\\
(1-q_k,\,q_k-h_k,\,h_k), & k\in\mathcal H.
\end{cases}
\label{eq:marginal-outcomes}
\end{equation}
For marginal counts $M_{ka}$ of outcome $a$ at core $k$, we minimise
the sum of the multinomial deviances,
\begin{equation}
\mathcal D_{\mathrm{comp}}(\bm\theta)
=2\sum_k\sum_{a:M_{ka}>0}M_{ka}
\ln\!\left[\frac{M_{ka}}{n_{\mathrm{pulse}}p_{ka}(\bm\theta)}\right].
\label{eq:objective}
\end{equation}
Minimising $\mathcal D_{\mathrm{comp}}$ maximises the composite
likelihood~\cite{varin2011overview}. For the fixed-pair comparison we
use bounded damped scoring in MATLAB with twelve starts relative to
the click-weighted centroid.
Coordinates are bounded to $[-2\sigma,2\sigma]$ and $\alpha$ to
$[0.01,1]$. We retain the lowest-objective solution and continue
optimisation from that point if necessary for convergence.

\subsection{Localisation error and Fisher information}

For each acquisition the pair position error is evaluated over the
two possible emitter assignments,
\begin{equation}
\epsilon =
\left[
\frac{1}{2}\min_{\pi\in S_2}
\sum_{i=1}^{2}
\lVert\widehat{\mathbf r}_i-\mathbf r_{\pi(i)}\rVert^2
\right]^{1/2},
\label{eq:pair-error}
\end{equation}
where $S_2$ denotes the two permutations. We report the RMS of
$\epsilon$ over repeated acquisitions for each configuration, and its
median and 90th percentile across the ensemble.

For the full pulse-resolved record, the classical Fisher information is
\begin{equation}
F_{ab} =
n_{\mathrm{pulse}}\!
\sum_{e\in\mathcal E(N_c,\mathcal H)}
\frac{(\partial_a Q_e)(\partial_b Q_e)}{Q_e},
\label{eq:fisher}
\end{equation}
where $\partial_a Q_e=\partial Q_e/\partial\theta_a$. At a regular,
locally identifiable configuration this gives a local standard-deviation
scale proportional to $n_{\mathrm{pulse}}^{-1/2}$. The empirical error
distributions also capture reconstructions in spatially separated
solution branches.

\section{Symmetry-induced degeneracy and its resolution}
\label{sec:symmetry-degeneracy}

In the seven-core bundle, a marginal degeneracy occurs when distinct
configurations $A$ and $B$ give $q_k^A=q_k^B$ at every core, with
$q_k$ from Eq.~\eqref{eq:threshold-click-probability}. Local precision
and global distinguishability are separate properties. Joint readout may
resolve such a degeneracy (Sec.~\ref{sec:cross-core}).

\begin{figure}[!tbhp]
\centering
\input{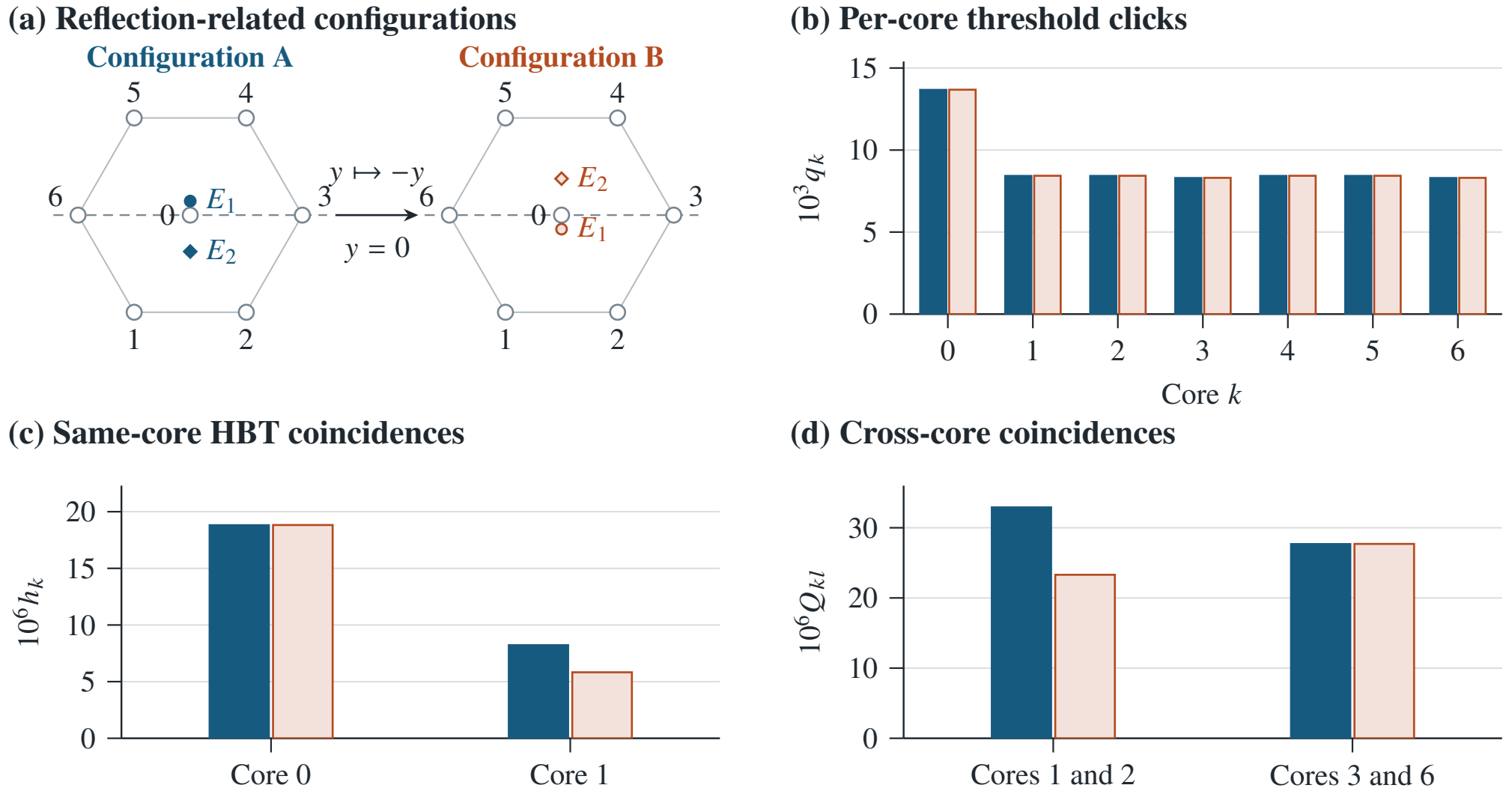}
\caption{Resolving a reflection ambiguity. (a) $B$ is $A$ reflected
about $y=0$ (separation $0.45\sigma$, $\alpha=0.40$,
$P_{0,1}=C_0=0.10$, $\eta_k=1$). $E_1$ and $E_2$ denote the brighter
and fainter emitters, respectively. (b) Identical marginal click rates.
(c) Same-core coincidences agree at core $0$ and differ at core $1$.
(d) Cross-core coincidences agree for cores $3$ and $6$ and differ
for cores $1$ and $2$.}
\label{fig:symmetry-degeneracy}
\end{figure}

For equal core efficiencies, reflection in $y=0$ exchanges cores $1$
and $5$ and cores $2$ and $4$, leaving cores $0$, $3$ and $6$ fixed.
If $A$ satisfies $q_1^A=q_5^A$ and $q_2^A=q_4^A$, its reflected
configuration $B$ has the same marginal click probabilities
(Fig.~\ref{fig:symmetry-degeneracy}). Rotating the plane gives the
other two symmetry families.

\subsection{HBT placement and identifiability}

Write $h_k=Q_{kk}^{(\mathrm H)}=P_{1k}P_{2k}/2$
for the same-core coincidence probability of
Eq.~\eqref{eq:observable-event-probabilities}. With the common Gaussian response of
Eq.~\eqref{eq:gaussian-core-coupling}, this is
\begin{equation}
h_k =
\frac{a_1 a_2}{2}
\exp\!\left[-\frac{d^2}{4\sigma^2}
            -\frac{\lVert\mathbf R_k-\mathbf c\rVert^2}{\sigma^2}\right],
\label{eq:hbt-midpoint}
\end{equation}
where $a_i=P_{0,i}\eta C_0$ is the peak detection probability at
common efficiency $\eta$, $\mathbf c=(\mathbf r_1+\mathbf r_2)/2$
is the arithmetic midpoint, and $d=\lVert\mathbf r_1-\mathbf r_2\rVert$.
The symmetry operation preserves $a_i$ and $d$ and reverses the signed
distance $c_\perp$ of the midpoint from the symmetry plane. Hence
\begin{equation}
\ln\frac{h_k^A}{h_k^B}=\frac{4R_{k,\perp}c_\perp^A}{\sigma^2},
\label{eq:hbt-symmetry-ratio}
\end{equation}
where $R_{k,\perp}$ is the signed distance of the core centre from
that plane.

For a distinct symmetry-related pair with equal threshold rates,
$c_\perp^A$ is nonzero. To see this, suppose the midpoint lies in the
plane. The emitters then have opposite normal coordinates, and
Eq.~\eqref{eq:hbt-midpoint} implies equal products $P_{1k}P_{2k}$ in
$A$ and $B$. Equal click rates therefore require equal sums
$P_{1k}+P_{2k}$. For nonzero normal coordinates, equality at a swapped
core pair with along-plane coordinate $X$ requires
\[
a_1 e^{-(X-x_1)^2/(2\sigma^2)}
=
a_2 e^{-(X-x_2)^2/(2\sigma^2)}.
\]
The two swapped core pairs have different values of $X$. The equality
at both values gives $x_1=x_2$ and $a_1=a_2$, so the symmetry operation
exchanges two equally bright emitters in the same scene.

Equation~\eqref{eq:hbt-symmetry-ratio} thus gives a placement rule.
For a particular degenerate pair, one HBT core whose centre lies
outside the relevant symmetry plane gives different coincidence
probabilities. With marginal readout, two outer HBT cores on different
diameters are necessary and sufficient to cover all three families.
A single outer core lies in one of the three planes, and the central
core lies in all three.

A stronger result applies to arbitrary two-emitter configurations in
the noiseless model with calibrated Gaussian responses. Threshold
probabilities on all seven cores and HBT probabilities on any three
noncollinear cores determine both positions and brightnesses up to
emitter labelling.
By Eq.~\eqref{eq:hbt-midpoint},
$\ln h_k+\lVert\mathbf R_k\rVert^2/\sigma^2$ is affine in $\mathbf R_k$.
Its values at three noncollinear sites determine $h_k$ at every core.
Then $P_{1k}+P_{2k}=q_k+2h_k$ and $P_{1k}P_{2k}=2h_k$ determine the
unordered pair of detection probabilities at each site.

For each emitter, $\ln P_{ik}+\lVert\mathbf R_k\rVert^2/(2\sigma^2)$
is an affine function of the core position. The unordered observations
determine the sum and the absolute difference of those functions at
each core. If two affine differences $D$ and $D'$ reproduce the absolute
differences, $(D-D')(D+D')=0$ at every core. Each line contains at most
three core centres, so seven centres require one factor to vanish
identically. The affine functions are therefore determined up to a
single global exchange, which fixes the emitter positions from their
slopes and the brightnesses from their intercepts. The alternating
three-HBT layout $k=1,3,5$ satisfies the noncollinearity condition.

\subsection{Examples across one sector}

To illustrate the degeneracies we consider a special case.  For $\alpha=0.40$, we fix the brighter emitter and solve the
click-rate equalities for the fainter position at each reflection
axis, requiring both emitters to lie within the outer hexagon.
Figure~\ref{fig:symmetry-sector} shades the number of matching axes
in one sector. Rotations by $60^\circ$ give the other sectors.

\begin{figure}[!tb]
\centering
\begingroup
\pgfplotstableread[col sep=comma]{figures/fig4data.csv}\figFourData
\newcommand{\figFourGet}[2]{\pgfplotstablegetelem{0}{#2}\of\figFourData\edef#1{\pgfplotsretval}}
\figFourGet{\figFourAXOne}{AX1}
\figFourGet{\figFourAXTwo}{AX2}
\figFourGet{\figFourAYOne}{AY1}
\figFourGet{\figFourAYTwo}{AY2}
\figFourGet{\figFourBXOne}{BX1}
\figFourGet{\figFourBXTwo}{BX2}
\figFourGet{\figFourBYOne}{BY1}
\figFourGet{\figFourBYTwo}{BY2}
\figFourGet{\figFourHA}{H_A}
\figFourGet{\figFourHB}{H_B}
\figFourGet{\figFourQA}{Q_A}
\figFourGet{\figFourQB}{Q_B}
\pgfplotstablegetrowsof{\figFourData}
\pgfmathtruncatemacro{\figFourLast}{\pgfplotsretval-1}
\def\figFourCurveZero{}
\pgfplotsinvokeforeach{0,...,\figFourLast}{%
  \pgfplotstablegetelem{#1}{X0}\of\figFourData
  \edef\figFourX{\pgfplotsretval}
  \pgfplotstablegetelem{#1}{Y0}\of\figFourData
  \edef\figFourCurveZero{\figFourCurveZero(\figFourX,\pgfplotsretval)}
}
\def\figFourCurveSixty{}
\pgfplotsinvokeforeach{0,...,\figFourLast}{%
  \pgfplotstablegetelem{#1}{X60}\of\figFourData
  \edef\figFourX{\pgfplotsretval}
  \pgfplotstablegetelem{#1}{Y60}\of\figFourData
  \edef\figFourCurveSixty{\figFourCurveSixty(\figFourX,\pgfplotsretval)}
}
\def\figFourCurveOneTwenty{}
\pgfplotsinvokeforeach{0,...,\figFourLast}{%
  \pgfplotstablegetelem{#1}{X120}\of\figFourData
  \edef\figFourX{\pgfplotsretval}
  \pgfplotstablegetelem{#1}{Y120}\of\figFourData
  \edef\figFourCurveOneTwenty{\figFourCurveOneTwenty(\figFourX,\pgfplotsretval)}
}
\definecolor{colourA}{HTML}{175A80}
\definecolor{colourB}{HTML}{B44B20}
\definecolor{ink}{HTML}{20282F}
\definecolor{coregrey}{HTML}{788691}
\tikzset{
  heading/.style={anchor=west,font=\normalsize\bfseries,text=ink,inner sep=0pt},
  axes/.style={draw=ink,line width=0.5pt},
  axis zero/.style={draw=ink,line width=0.72pt},
  axis sixty/.style={draw=ink,line width=0.72pt,dash pattern=on 3pt off 2pt},
  axis one twenty/.style={draw=ink,line width=0.84pt,densely dotted},
  sample/.style={draw=ink,fill=white,line width=0.75pt},
  core/.style={draw=coregrey,fill=white,line width=0.6pt},
  text label/.style={font=\small,text=ink,inner sep=1pt},
}
\resizebox{\linewidth}{!}{%
\begin{tikzpicture}[x=1cm,y=1cm]
\node[heading] at (0,7.07) {(a) Symmetry-related pairs in a $60^\circ$ sector};
\node[heading] at (8.25,7.07) {(b) A matched pair away from $x=0$};

\begin{scope}[shift={(1.07,1.94)},x=5.15cm,y=5.15cm]
  \path[fill=colourA,fill opacity=0.2800] (0,0)--plot coordinates {\figFourCurveZero}--cycle;
  \path[fill=colourA,fill opacity=0.2800] (0,0)--plot coordinates {\figFourCurveSixty}--cycle;
  \path[fill=colourA,fill opacity=0.2800] (0,0)--plot coordinates {\figFourCurveOneTwenty}--cycle;
  \draw[axis zero] plot coordinates {\figFourCurveZero};
  \draw[axis sixty] plot coordinates {\figFourCurveSixty};
  \draw[axis one twenty] plot coordinates {\figFourCurveOneTwenty};
  \draw[axes] (0,0)--(1,0)--(.5,0.8660254037844386)--cycle;

  \draw[axes] (0,0)--(0,.89);
  \foreach \x in {0,0.5,1}
    \draw[axes] (\x,0)--(\x,-.017) node[text label,anchor=north] {$\x$};
  \foreach \y in {0.25,0.5,0.75}
    \draw[axes] (0,\y)--(-.017,\y) node[text label,anchor=east] {$\y$};
  \node[text label,anchor=north] at (.52,-.061) {$x_1/\sigma$};
  \node[text label,rotate=90] at (-.166,.46) {$y_1/\sigma$};
  \node[text label,anchor=south west] at (.5,0.8660254037844386) {core 4};
  \node[text label,anchor=south west] at (1,0) {core 3};
  \draw[sample] (\figFourAXOne,\figFourAYOne) circle[radius=.017];
  \node[text label,anchor=west,fill=white,inner sep=1pt] at (.635,.128) {(b)};
\end{scope}

\node[text label,anchor=west] at (0,0.99) {Matching axes};
\foreach \x/\n/\opacity in {
    2.24/0/0,3.29/1/0.2800,4.34/2/0.4816,5.39/3/0.6268} {
  \fill[fill=colourA,fill opacity=\opacity] (\x,.89) rectangle ++(.26,.19);
  \draw[draw=coregrey!55,line width=0.25pt] (\x,.89) rectangle ++(.26,.19);
  \node[text label,anchor=west] at (\x+.30,.99) {\n};
}
\node[text label,anchor=west] at (0,.40) {Symmetry axis};
\draw[axis zero] (2.24,.40)--++(.42,0);
\node[text label,anchor=west] at (2.71,.40) {$0^\circ$};
\draw[axis sixty] (3.56,.40)--++(.42,0);
\node[text label,anchor=west] at (4.03,.40) {$60^\circ$};
\draw[axis one twenty] (4.98,.40)--++(.42,0);
\node[text label,anchor=west] at (5.45,.40) {$120^\circ$};

\begin{scope}[shift={(12.00,3.94)},x=2.58cm,y=2.58cm]
  \fill[colourA!7] (0,0)--(1,0)--(.5,0.8660254037844386)--cycle;
  \draw[draw=coregrey!55,line width=0.5pt]
    (-.5,-0.8660254037844386)--(.5,-0.8660254037844386)--(1,0)--
    (.5,0.8660254037844386)--(-.5,0.8660254037844386)--(-1,0)--cycle;
  \draw[densely dashed,draw=coregrey,line width=0.55pt] (-1.12,0)--(1.12,0);
  \node[text label,anchor=west,text=coregrey] at (1.12,0) {$y=0$};
  \foreach \x/\y in {
    0/0,-.5/-0.8660254037844386,1/0,.5/0.8660254037844386,-.5/0.8660254037844386,-1/0}
    \draw[core] (\x,\y) circle[radius=.040];
  \draw[core,draw=ink,line width=0.82pt] (.5,-0.8660254037844386) circle[radius=.050];
  \node[text label,anchor=east] at (-.57,-0.8660254037844386) {core 1};
  \node[text label,anchor=west] at (.57,-0.8660254037844386) {core 2};

  \draw[draw=colourA,fill=colourA,line width=0.68pt] (\figFourAXOne,\figFourAYOne) circle[radius=.030];
  \node[diamond,draw=colourA,fill=colourA,minimum size=4.2pt,inner sep=0pt,line width=0.68pt]
    at (\figFourAXTwo,\figFourAYTwo) {};
  \draw[draw=colourB,fill=colourB!18,line width=0.68pt] (\figFourBXOne,\figFourBYOne) circle[radius=.030];
  \node[diamond,draw=colourB,fill=colourB!18,minimum size=4.2pt,inner sep=0pt,line width=0.68pt]
    at (\figFourBXTwo,\figFourBYTwo) {};
  \node[text label,anchor=west,text=colourA,xshift=4pt] at (\figFourAXOne,\figFourAYOne) {$E_1^A$};
  \node[text label,anchor=west,text=colourA,xshift=4pt] at (\figFourAXTwo,\figFourAYTwo) {$E_2^A$};
  \node[text label,anchor=west,text=colourB,xshift=4pt] at (\figFourBXOne,\figFourBYOne) {$E_1^B$};
  \node[text label,anchor=west,text=colourB,xshift=4pt] at (\figFourBXTwo,\figFourBYTwo) {$E_2^B$};
\end{scope}

\node[text label,anchor=west] at (8.39,1.27) {Coincidences per $10^6$ pulses};
\node[text label,text=colourA] at (13.97,1.27) {$A$};
\node[text label,text=colourB] at (15.04,1.27) {$B$};
\node[text label,anchor=west] at (8.39,.80) {Core 2 (HBT)};
\node[text label,text=colourA] at (13.97,.80) {\pgfmathprintnumber[fixed,precision=2,fixed zerofill]{\figFourHA}};
\node[text label,text=colourB] at (15.04,.80) {\pgfmathprintnumber[fixed,precision=2,fixed zerofill]{\figFourHB}};
\node[text label,anchor=west] at (8.39,.36) {Cores 1 and 2};
\node[text label,text=colourA] at (13.97,.36) {\pgfmathprintnumber[fixed,precision=2,fixed zerofill]{\figFourQA}};
\node[text label,text=colourB] at (15.04,.36) {\pgfmathprintnumber[fixed,precision=2,fixed zerofill]{\figFourQB}};
\end{tikzpicture}
}
\endgroup
\caption{Symmetry-induced degeneracies at $\alpha=0.40$.
(a) Each point fixes the brighter emitter. Shading counts the axes
that admit a fainter position giving an exact threshold match
between distinct configurations. Line styles identify the boundaries
for the three axes. (b) The marked point has one matching axis,
$y=0$. The lower part of (b) shows the expected coincidence counts
per million pulses for HBT at core $2$ and for cross-core readout of
cores $1$ and $2$.}
\label{fig:symmetry-sector}
\end{figure}

Table~\ref{tab:symmetry-examples} gives examples with three,
two and one matching axes, respectively. Each row is a distinct
$A$--$B$ pair with identical marginal click rates. A zero in either
HBT column identifies a core on the reflection plane. The other
column distinguishes the pair. For the marked single-axis example
in Fig.~\ref{fig:symmetry-sector}(b), core $2$ gives 10.46 and 7.40
expected HBT coincidences per million pulses for $A$ and $B$.

\begin{table}[!tb]
\centering
\caption{Examples with three, two and one matching symmetry axes.
Each group fixes the brighter position in $A$ and lists matched pairs
for axes at angle $\beta$ to the $x$ axis. The last columns give the
absolute differences in coincidences per million pulses,
with $\Delta h_k=h_k^A-h_k^B$. Coordinates are rounded.}
\label{tab:symmetry-examples}
\small
\setlength{\tabcolsep}{2.1pt}
\begin{tabular}{@{}c r c c c c r r@{}}
\toprule
Axes & $\beta$ & $\mathbf r_{1A}/\sigma$ & $\mathbf r_{2A}/\sigma$
     & $\mathbf r_{1B}/\sigma$ & $\mathbf r_{2B}/\sigma$
     & $10^6|\Delta h_1|$ & $10^6|\Delta h_2|$\\
\midrule
3 & $0^\circ$   & $(0.180,\,0.090)$ & $(0.181,\,-0.230)$
  & $(0.180,\,-0.090)$ & $(0.181,\,0.230)$ & 1.40 & 2.01\\
  & $60^\circ$  & & $(-0.163,\,0.289)$
  & $(-0.012,\,0.201)$ & $(0.332,\,0.003)$ & 0 & 1.75\\
  & $120^\circ$ & & $(-0.477,\,-0.290)$
  & $(-0.168,\,-0.111)$ & $(0.489,\,0.269)$ & 3.93 & 0\\
\addlinespace[3pt]
2 & $0^\circ$ & $(0.350,\,0.170)$ & $(0.351,\,-0.456)$
  & $(0.350,\,-0.170)$ & $(0.351,\,0.456)$ & 2.04 & 4.11\\
  & $60^\circ$ & & $(-0.377,\,0.591)$
  & $(-0.028,\,0.388)$ & $(0.700,\,-0.031)$ & 0 & 2.76\\
\addlinespace[3pt]
1 & $0^\circ$ & $(0.600,\,0.125)$ & $(0.602,\,-0.325)$
  & $(0.600,\,-0.125)$ & $(0.602,\,0.325)$ & 0.92 & 3.06\\
\bottomrule
\end{tabular}
\end{table}

\subsection{Lifting the degeneracy by displacement}

A known bundle displacement can lift a marginal degeneracy by
providing an additional spatial sample. For Fig.~\ref{fig:symmetry-sector}(b),
a shift $\boldsymbol\delta=(0,0.10\sigma)$ produces a difference
$4.65\times10^{-6}$ per pulse in the core-$4$ click rates.
The displaced click probability is about $8.7\times10^{-3}$,
and the core-$2$ HBT coincidence probability is of order $10^{-5}$.
For a binary event with probability $p$, the variance of the estimated
probability after $N$ pulses is $p(1-p)/N$. Comparing dithering and
fixed-position HBT therefore requires accounting for event
probabilities, their differences and exposure at each position.
Dithering introduces further spatial samples through known bundle
motion. Here our focus is the information available from photon
correlations with a stationary bundle. A quantitative comparison with
dithering requires specifying the displacement sequence, registration
precision and allocation of exposure between positions, all of which
depend on the experimental implementation.

\section{Fixed-pair localisation with marginal and joint readout}
\label{sec:finite-count}

\begin{figure}[!tbhp]
\centering
\begingroup
\pgfplotstableread[col sep=comma]{figures/fig5data.csv}\figFiveData
\pgfplotstablegetelem{0}{NumExposures}\of\figFiveData
\edef\figFiveRows{\pgfplotsretval}
\pgfplotstablegetelem{0}{XMin}\of\figFiveData
\edef\figFiveXMin{\pgfplotsretval}
\pgfplotstablegetelem{0}{XMax}\of\figFiveData
\edef\figFiveXMax{\pgfplotsretval}
\pgfplotstablegetelem{0}{YMin}\of\figFiveData
\edef\figFiveYMin{\pgfplotsretval}
\pgfplotstablegetelem{0}{YMax}\of\figFiveData
\edef\figFiveYMax{\pgfplotsretval}
\pgfplotstablegetelem{0}{ScaleYMin}\of\figFiveData
\edef\figFiveScaleMin{\pgfplotsretval}
\pgfplotstablegetelem{0}{ScaleYMax}\of\figFiveData
\edef\figFiveScaleMax{\pgfplotsretval}

\definecolor{figFiveEmitterOne}{rgb}{.09,.35,.55}
\definecolor{figFiveEmitterTwo}{rgb}{.72,.28,.13}
\definecolor{figFiveMarginal}{rgb}{.25,.27,.30}
\definecolor{figFiveJoint}{rgb}{.10,.39,.65}
\definecolor{figFiveHBT}{rgb}{.72,.28,.13}

\newcommand{\figFiveContours}[2]{%
  \addplot[gray!65,only marks,mark=o,mark size=1.3pt,
    mark options={fill=gray!15,solid}]
    table[x=CoreX,y=CoreY]{\figFiveData};
  \addplot[figFiveEmitterOne,no marks,line width=.85pt]
    table[x=C#1L#2E1X,y=C#1L#2E1Y]{\figFiveData};
  \addplot[figFiveEmitterTwo,no marks,line width=.85pt]
    table[x=C#1L#2E2X,y=C#1L#2E2Y]{\figFiveData};
  \addplot[black,only marks,mark=+,mark size=2.4pt]
    table[x=TrueX,y=TrueY]{\figFiveData};
}
\newcommand{\figFiveExposure}[1]{%
  \pgfplotstablegetelem{\numexpr#1-1\relax}{ContourPulses}\of\figFiveData
  \pgfmathprintnumber[sci,precision=1]{\pgfplotsretval} pulses%
}
\newcommand{\figFivePanelLetter}[1]{(\char\numexpr96+#1\relax)}

\begin{tikzpicture}
\begin{groupplot}[
  group style={group size=3 by \figFiveRows,
    horizontal sep=.85cm,vertical sep=.65cm,
    x descriptions at=edge bottom,y descriptions at=edge left},
  width=.242\linewidth,height=.242\linewidth,scale only axis,
  axis equal image,
  xmin=\figFiveXMin,xmax=\figFiveXMax,
  ymin=\figFiveYMin,ymax=\figFiveYMax,
  title style={font=\footnotesize,align=center},
  tick label style={font=\footnotesize},
  label style={font=\footnotesize},
  max space between ticks=35,scaled ticks=false,
  tick align=inside,axis lines=box,unbounded coords=jump,
  filter discard warning=false,
  xlabel={$x/\sigma$},
]
\pgfplotsinvokeforeach{1,...,\figFiveRows}{%
  \nextgroupplot[
    title={\ifnum#1=1 Marginal threshold\fi},
    ylabel={\shortstack{\figFivePanelLetter{#1}\ \figFiveExposure{#1}\\$y/\sigma$}}]
  \figFiveContours{#1}{1}
  \nextgroupplot[title={\ifnum#1=1 Joint threshold\fi}]
  \figFiveContours{#1}{2}
  \nextgroupplot[title={\ifnum#1=1 Joint all HBT\fi}]
  \figFiveContours{#1}{3}
}
\end{groupplot}
\end{tikzpicture}

\par\smallskip
{\footnotesize
  \textcolor{figFiveEmitterOne}{\rule[.4ex]{1em}{.85pt}}\,Emitter 1
  \quad
  \textcolor{figFiveEmitterTwo}{\rule[.4ex]{1em}{.85pt}}\,Emitter 2
  \quad $+$\,True positions\par}
\smallskip
\begin{tikzpicture}
\begin{axis}[
  width=.91\linewidth,height=.37\linewidth,
  title={\figFivePanelLetter{\numexpr\figFiveRows+1\relax} Pulse-count scaling},
  xmode=log,ymode=log,
  xlabel={Excitation pulses},ylabel={Pair position RMSE$/\sigma$},
  title style={font=\footnotesize},
  tick label style={font=\footnotesize},
  label style={font=\footnotesize},
  grid=major,major grid style={black!13},tick align=inside,
  unbounded coords=jump,filter discard warning=false,
  legend pos=south west,
  legend style={draw=none,fill=white,font=\footnotesize},
]
\pgfplotsinvokeforeach{1,...,\figFiveRows}{%
  \pgfplotstablegetelem{\numexpr#1-1\relax}{ContourPulses}\of\figFiveData
  \edef\figFivePulse{\pgfplotsretval}
  \addplot[gray!65,dotted,forget plot] coordinates {
    (\figFivePulse,\figFiveScaleMin) (\figFivePulse,\figFiveScaleMax)};
}
\addplot[figFiveMarginal,dashed,mark=o,mark size=1.45pt,thick]
  table[x=Pulses,y=RMSE1]{\figFiveData};
\addlegendentry{Marginal threshold}
\addplot[figFiveJoint,dashdotted,mark=square,mark size=1.45pt,thick]
  table[x=Pulses,y=RMSE2]{\figFiveData};
\addlegendentry{Joint threshold}
\addplot[figFiveHBT,mark=diamond,mark size=1.45pt,thick]
  table[x=Pulses,y=RMSE3]{\figFiveData};
\addlegendentry{Joint all HBT}
\addplot[black,dotted,no marks] table[x=Pulses,y=Guide]{\figFiveData};
\addlegendentry{$n_{\mathrm{pulse}}^{-1/2}$}
\end{axis}
\end{tikzpicture}
\endgroup
\caption{Finite-count localisation of a fixed emitter pair with the
seven-core bundle. (a,b) Highest-density contours enclosing $39.35\%$ of
each emitter's estimated position distribution at $3\times10^7$ and
$10^8$ excitation pulses. The three columns compare marginal threshold,
joint threshold and joint all-HBT fits. Crosses mark the true positions.
(c) Pair position RMSE across 300 acquisitions at each pulse count. The dotted
$n_{\mathrm{pulse}}^{-1/2}$ line gives a reference slope.}
\label{fig:scaling}
\end{figure}
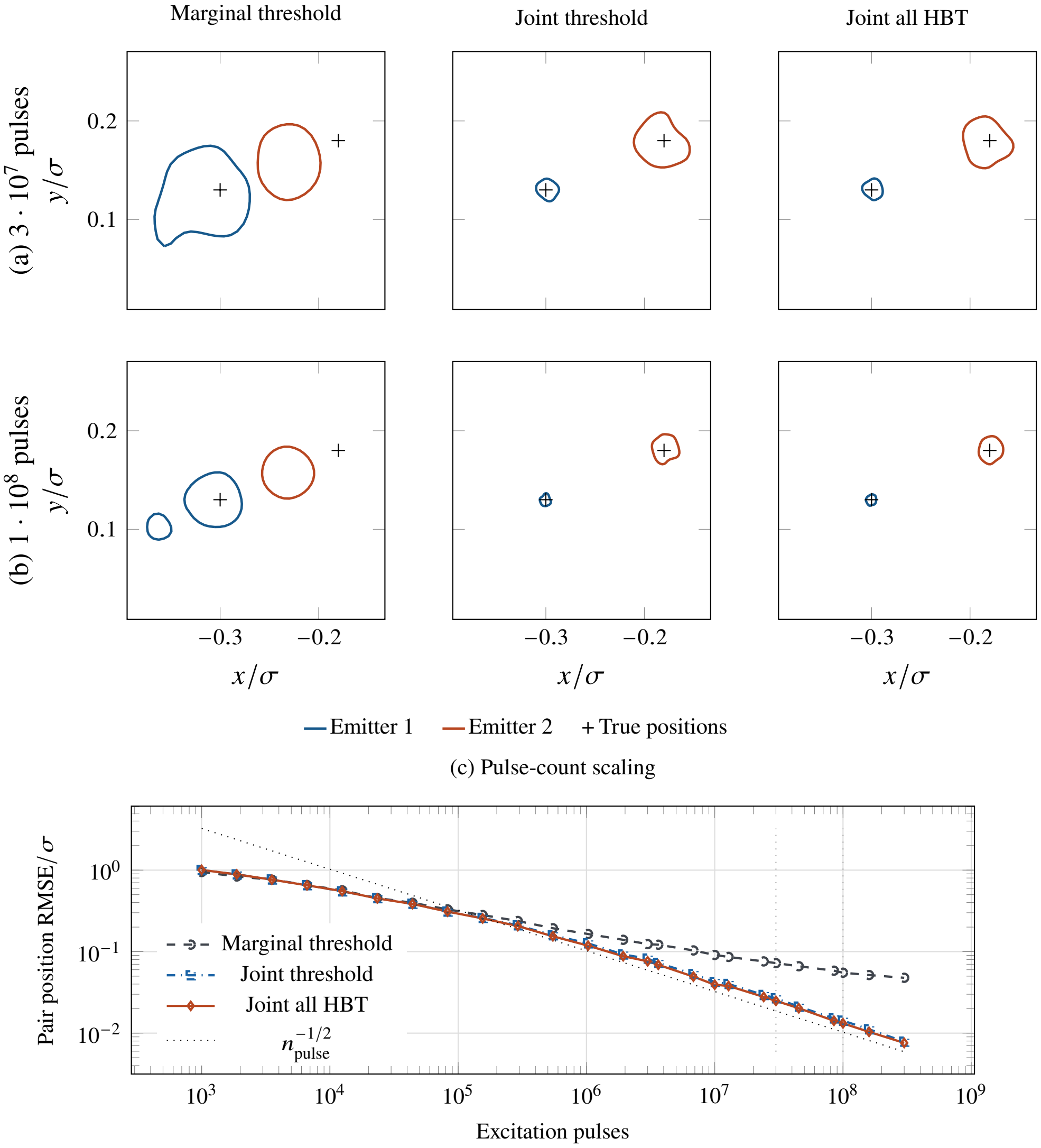

For the seven-core bundle, Fig.~\ref{fig:scaling} follows emitters at
$(-0.30,0.13)\sigma$ and $(-0.18,0.18)\sigma$ (separation
$0.13\sigma$, $\alpha=0.40$). The bright-emitter on-axis detection
probability is $0.01$ and channel efficiencies are equal.
We use 300 acquisitions per pulse budget, reconstructing each
simulated record with marginal threshold, joint threshold and joint
all-HBT readout. The joint fits minimise
Eq.~\eqref{eq:joint-deviance} with the same starting-point policy and
parameter bounds.

The marginal threshold contours in Fig.~\ref{fig:scaling}(a,b)
miss the fainter emitter's true position, and at $10^8$ pulses the
brighter-emitter contour has a detached lobe. Both joint fits enclose
the true positions at both exposures. At $10^8$ pulses the pair RMSEs
are $0.0551\sigma$, $0.0142\sigma$ and $0.0132\sigma$ for marginal
threshold, joint threshold and joint all-HBT readout, respectively.
Retaining the cross-core coincidences reduces the RMSE by 74\%,
and HBT provides a further 7.3\% reduction relative to joint threshold.

The curves in Fig.~\ref{fig:scaling}(c) separate appreciably at around
$10^6$ pulses. Analogous to the acquisition-time knee in scanning
correlation microscopy~\cite{Vasquez-Lozano_2024}, this identifies
an approximate crossover $n_{\mathrm{knee}}\sim10^6$, giving
$t_{\mathrm{knee}}=n_{\mathrm{knee}}/f_{\mathrm{rep}}$ at repetition
rate $f_{\mathrm{rep}}$. From $3\times10^7$ to $3\times10^8$ pulses,
the joint threshold and all-HBT RMSEs decrease by factors of 3.40 and
3.28, close to $\sqrt{10}$ for $n_{\mathrm{pulse}}^{-1/2}$ scaling.
The marginal threshold decrease is only a factor of 1.51.
The detached lobe illustrates the finite-count manifestation of the ambiguities discussed in Sec.~\ref{sec:symmetry-degeneracy}, with some marginal fits converging to an alternative solution branch even at high exposure.

\FloatBarrier
\section{Cross-core coincidences with pulse-synchronous readout}
\label{sec:cross-core}

\subsection{Acquisition and reflection ambiguity}

Cross-core coincidences require a common excitation clock and
readout that assigns clicks to individual pulses. This can use
time-tagging with calibrated channel delays or pulse-triggered binary
click patterns~\cite{tenne2019super,seitz2026counting}. Accumulating
the event histogram of Eq.~\eqref{eq:global-multinomial} avoids
transmitting the full event stream. This uses one threshold detector
per core with additional electronic coincidence processing across
channels at the excitation rate.
Lupo \emph{et al.} used coherent interference between collectors for three-dimensional localisation~\cite{lupo2020quantumlimits}.
Here separate detection and real click-pattern probabilities
$Q_e$ give transverse positions.

In the Gaussian model, consider cores $k$ and $l$ whose centres have the
same signed distance $R_\perp$ from the reflection plane. Under the
reflection $A\mapsto B$, the two products $P_{1k}P_{2l}$ and
$P_{1l}P_{2k}$ in $Q_{kl}$ acquire the same factor, since the
along-plane coordinates are preserved and both cores have the same
normal coordinate. Thus
\begin{equation}
\ln\frac{Q_{kl}^{A}}{Q_{kl}^{B}}
=
\frac{2R_\perp(r_{1,\perp}^A+r_{2,\perp}^A)}{\sigma^2}
=
\frac{4R_\perp c_\perp^A}{\sigma^2},
\qquad k<l,\quad R_{k,\perp}=R_{l,\perp}=R_\perp.
\label{eq:cross-core-symmetry-ratio}
\end{equation}
For distinct pairs with equal marginal rates,
$c_\perp^A\ne0$ (Sec.~\ref{sec:symmetry-degeneracy}), so cores at
the same nonzero $R_\perp$ distinguish them. In
Fig.~\ref{fig:symmetry-degeneracy}(d), cores $1$ and $2$ give 32.93
and 23.30 coincidences per million pulses for $A$ and $B$, while
cores $3$ and $6$ give 27.70 for each. Figure~\ref{fig:symmetry-sector}(b)
gives a second example. Rotation covers the other reflection planes.

\subsection{Localisation from joint click patterns}

We fit the event histogram over $\mathcal E(N_c,\mathcal H)$ from
Eq.~\eqref{eq:event-space} by minimising the multinomial deviance
\begin{equation}
\mathcal D_{\mathrm{joint}}(\bm\theta)=
2\sum_{e:\,N_e>0}N_e
\ln\!\left[\frac{N_e}{n_{\mathrm{pulse}}Q_e(\bm\theta)}\right].
\label{eq:joint-deviance}
\end{equation}
We use bounded damped scoring with analytic derivatives in MATLAB.
For the ensemble in Figs.~\ref{fig:joint-scaling} and
\ref{fig:joint-allocation}, we use ten starts with initial coordinates
drawn uniformly from $[-\sigma,\sigma]$ and relative brightness from
$[0.01,1]$. The coordinates are bounded to $[-2\sigma,2\sigma]$ and
the relative brightness to $[0.01,1]$. We retain the converged fit with
the lowest deviance when available and continue optimisation from the
best candidate if necessary. An independent implementation using
bounded trust-region reflective least squares in SciPy~\cite{virtanen2020scipy}
gave similar scaling and detector-allocation trends.

For each scene, we match converged estimates to the true emitter
positions as in Eq.~\eqref{eq:pair-error}. The effective width measures
the central spread of repeated estimates. For each emitter we take the
convex hull of the closest fraction $1-e^{-1/2}$ of the estimates to
their sample mean.
The hull area $A_i$ gives the equal-area circular diameter
$w_i=2\sqrt{A_i/\pi}$. The pair width is $w_{\mathrm{eff}}=(w_1+w_2)/2$.
At a locally identifiable configuration, the positional block $\Sigma_i$
of the inverse Fisher information from Eq.~\eqref{eq:fisher} gives
the corresponding local Gaussian diameter
\begin{equation}
w_{\mathrm F,i}=2(\det\Sigma_i)^{1/4},\qquad
w_{\mathrm F}=\frac{w_{\mathrm F,1}+w_{\mathrm F,2}}{2}.
\label{eq:fisher-width}
\end{equation}
The Fisher width scales as $n_{\mathrm{pulse}}^{-1/2}$.

For configuration $j$, let $R_j=\sqrt{\langle\epsilon^2\rangle_j}$
be the pair RMSE over converged fits. The joint-fit ensemble reports
coordinate RMSE
$R_{j,\mathrm{coord}}=R_j/\sqrt{2}$ (averaging squared errors over
all four coordinates). This measure includes bias and reconstructions
in displaced solution branches.

\subsection{Localisation performance across configurations}

\begin{figure}[!t]
\centering
\input{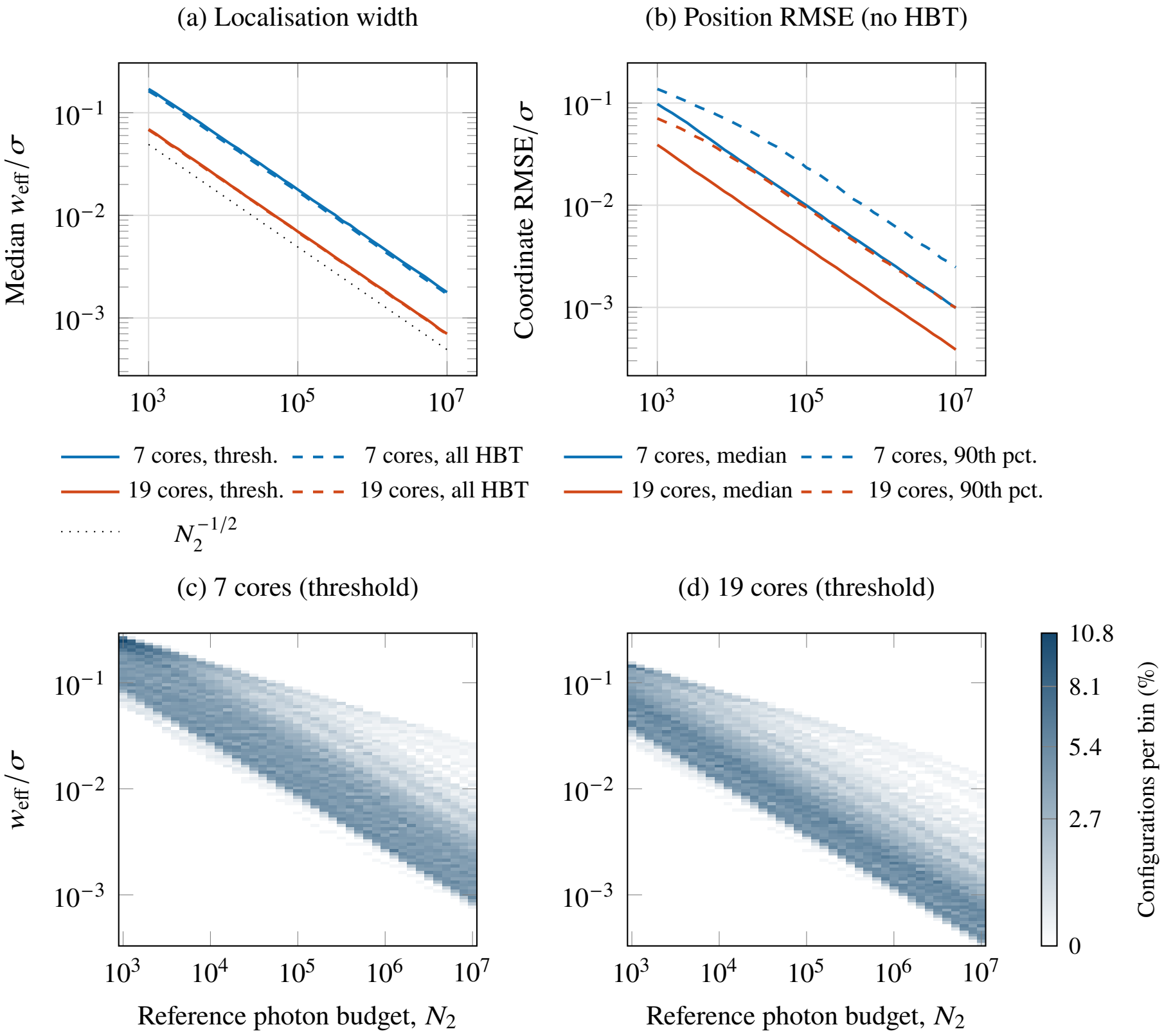}
\caption{Finite-count performance of joint fits for 1000 emitter
configurations with 600 acquisitions per configuration, detector layout
and photon budget of Eq.~\eqref{eq:reference-exposure}. (a) Median
effective localisation width for seven- and nineteen-core bundles
with threshold and all-HBT readout. The dotted line gives the
$N_2^{-1/2}$ reference slope. (b) Median (solid) and 90th percentile
(dashed) of the configuration-level coordinate RMSE,
$R_{j,\mathrm{coord}}=R_j/\sqrt{2}$, for threshold readout.
(c,d) Distributions of the effective localisation width for seven and
nineteen cores, respectively, with threshold readout. Each column
contains the same 1000 emitter configurations. The distributions
use common logarithmic width bins and a shared power-scaled colour map
indicating the percentage of configurations in each bin.}
\label{fig:joint-scaling}
\end{figure}

The joint-fit ensemble comprises 1000 randomly sampled emitter configurations. Separations are uniform on $[0,0.5\sigma]$, orientations are uniform
on $[0,2\pi)$, and $\alpha$ is uniform on $[0.01,1]$.
The bundle displacement relative to the combined intensity maximum
is Gaussian with standard deviation $0.25\sigma$ in each coordinate.
We use $P_{0,1}=1$, $P_{0,2}=\alpha P_{0,1}$, $C_0=0.05$ and
$\eta_k=1$. The 41 logarithmically spaced reference photon budgets
span $N_2=10^3$ to $10^7$, where $N_2$ is the target expected number
of photons collected from the weaker emitter by an on-axis reference
core. At common efficiency $\eta$, the corresponding pulse count is
\begin{equation}
n_{\mathrm{pulse}}=\left\lceil
\frac{N_2}{P_{0,2}C_0\eta}
\right\rceil .
\label{eq:reference-exposure}
\end{equation}
We simulate 600 acquisitions per configuration, budget and layout
for threshold and all-HBT readout of both bundles. At $N_2=10^7$ we
also evaluate the other HBT layouts in Fig.~\ref{fig:bundle-configurations}.
The configurations and underlying simulated records are shared across
layouts. All plotted widths are estimable, and 99.98\% of the
$1.02\times10^8$ reconstructions converged.

Figure~\ref{fig:joint-scaling}(a) shows the median effective width
for threshold-only and all-HBT readout. The width decreases
approximately as $N_2^{-1/2}$ even with threshold readout. Fits in
logarithmic coordinates over the 41 budgets give exponents of
$-0.4971$ and $-0.4987$ for seven and nineteen threshold cores,
respectively. At $N_2=10^7$, the median widths for seven cores are
$1.78\times10^{-3}\sigma$ and $1.71\times10^{-3}\sigma$ for threshold and all-HBT readout.
The corresponding nineteen-core widths are $7.01\times10^{-4}\sigma$
and $6.92\times10^{-4}\sigma$.

Figure~\ref{fig:joint-scaling}(b) shows the median and 90th percentile
of the configuration-level coordinate RMSE for threshold readout.
The fitted exponents of the median are $-0.5006$ and $-0.4999$ for
seven and nineteen cores, respectively. The 90th percentile
decreases at higher exposures, reaching
$2.47\times10^{-3}\sigma$ and $9.93\times10^{-4}\sigma$ at $N_2=10^7$.
The corresponding pair RMSEs are $3.50\times10^{-3}\sigma$ and
$1.40\times10^{-3}\sigma$. Figures~\ref{fig:joint-scaling}(c,d)
show that the width reduction with nineteen cores extends across
the configuration ensemble.

\FloatBarrier
\subsection{Benefit of additional HBT modules}

The widths in Fig.~\ref{fig:joint-scaling} describe the localisation
precision of each layout. For each configuration $j$ at a fixed
reference exposure, we form the ratio of its effective width with
alternative layout $B$ to that with baseline $A$. We express the
geometric mean of these paired width ratios as a percentage reduction,
\begin{equation}
G_{B|A}=100\left[1-\exp\left(
\left\langle\ln\frac{w_{\mathrm{eff},B,j}}{w_{\mathrm{eff},A,j}}
\right\rangle_j\right)\right],
\label{eq:paired-gain}
\end{equation}
where $\langle\cdot\rangle_j$ averages over configurations.
Each configuration contributes its relative change in width, and a
positive value of $G_{B|A}$ indicates improved localisation.

\begin{figure}[!tbhp]
\centering
\input{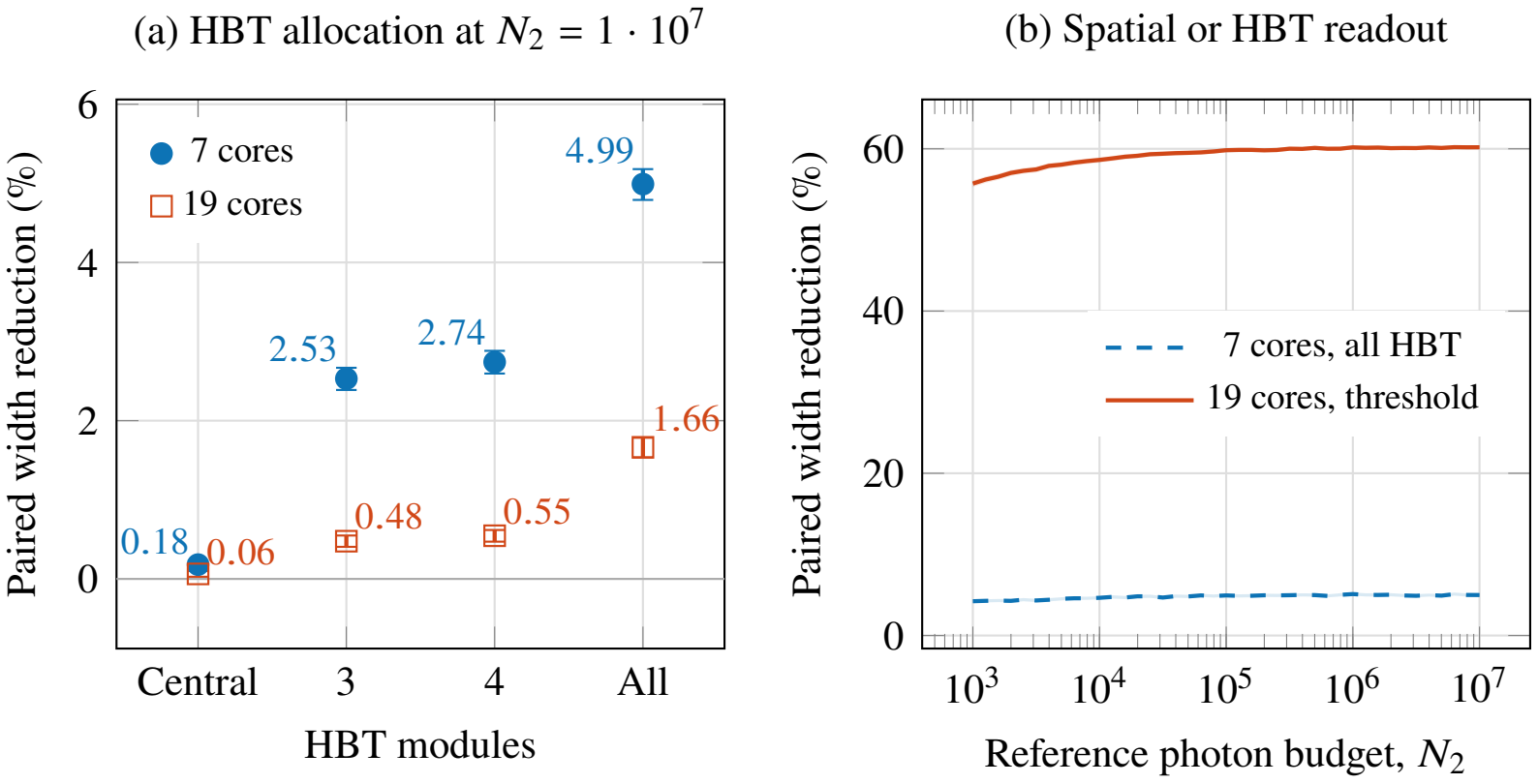}
\caption{Percentage reduction in localisation width for joint fits
(Eq.~\eqref{eq:paired-gain}). (a) HBT gains at $N_2=10^7$ relative
to threshold-only readout of the same bundle. \emph{All} denotes HBT
on every core of that bundle. (b) Gains from seven all-HBT cores
and nineteen threshold cores, both relative to seven threshold
cores, versus reference photon budget. Error bars and bands give
pointwise 95\% intervals from 2000 whole-configuration bootstrap
resamples of the same 1000 configurations.}
\label{fig:joint-allocation}
\end{figure}

In Fig.~\ref{fig:joint-allocation}(a), the baseline is threshold-only
readout of the same bundle. At $N_2=10^7$, adding three first-ring
HBT modules reduces the width by 2.53\% for seven cores and 0.48\%
for nineteen cores. Converting all cores to HBT gives reductions
of 4.99\% and 1.66\%, respectively. A central module alone gives
0.18\% and 0.06\%, and adding it to the three first-ring modules
gives total reductions of 2.74\% and 0.55\%.

In Fig.~\ref{fig:joint-allocation}(b), both alternatives share the
seven-core threshold-only baseline. The seven-core all-HBT layout
uses 14 detectors. The nineteen-core threshold layout uses 19
detectors, adding spatial samples and increasing photon collection.
Its reduction relative to seven threshold cores is 55.71\%
at $N_2=10^3$ and 60.19\% at $N_2=10^7$. This comparison uses the same
reference exposure for each emitter configuration across layouts.

At fixed $N_2$ and $\alpha$, Eq.~\eqref{eq:reference-exposure}
gives $n_{\mathrm{pulse}}\propto P_{0,1}^{-1}$ (apart from rounding).
Same-core and cross-core coincidence probabilities scale as $P_{0,1}^2$,
so their expected counts scale as $P_{0,1}$. In the brightness sweep in
Table~\ref{tab:emission-sweep}, each value of $P_{0,1}$ uses the same
set of 20 emitter configurations. Reducing $P_{0,1}$ from 1 to 0.01
increases the seven-core threshold coordinate RMSE from
$0.0121\sigma$ to $0.0307\sigma$ and decreases the all-HBT Fisher-width
reduction from 4.50\% to 0.87\%.

\begin{table}[!tbhp]
\centering
\caption{Joint-fit performance versus emitter brightness at $N_2=10^5$
(20 configurations, 100 acquisitions each). RMSE is the median
configuration-level coordinate RMSE. All-HBT Fisher-width reductions
are evaluated at the true emitter parameters and use geometric means
of paired ratios relative to threshold readout.}
\label{tab:emission-sweep}
\small
\setlength{\tabcolsep}{5pt}
\begin{tabular}{@{}crrrr@{}}
\toprule
$P_{0,1}$ &
\multicolumn{2}{c}{\shortstack{Threshold-only\\coordinate RMSE$/\sigma$}} &
\multicolumn{2}{c}{\shortstack{All-HBT Fisher-width\\reduction (\%)}}\\
\cmidrule(lr){2-3}\cmidrule(l){4-5}
& 7 cores & 19 cores & 7 cores & 19 cores\\
\midrule
1    & 0.0121 & 0.00466 & 4.50 & 1.43\\
0.1  & 0.0203 & 0.00714 & 2.18 & 0.64\\
0.01 & 0.0307 & 0.0141 & 0.87 & 0.25\\
\bottomrule
\end{tabular}
\end{table}

\section{Conclusions}

Multicore fibre bundles provide parallel spatial samples for
photon-correlation nanoscopy. The effectiveness of this architecture
depends on the spatial samples collected and the photon statistics
retained across them. Per-core threshold-click rates can leave
ambiguities in emitter position, and suitably placed HBT modules supply
additional localisation information. When the detector array is read
synchronously with excitation, coincidences between cores are themselves
photon-correlation measurements. In our joint reconstructions they
resolve the reflection ambiguities and recover approximately
inverse-square-root scaling of the localisation width.

At matched throughput and detection efficiency, pooling both HBT
outputs recovers the unsplit detector record. The refined HBT record
therefore preserves the existing information and can improve
localisation~\cite{cover2006elements}. Our ensemble results quantify
the relative gains from this additional information and from collecting
more spatial samples. Across the ensemble, adding a second ring of
threshold-detected cores reduces localisation width by approximately
56--60\% at matched excitation exposure. Equipping all seven cores
with HBT reduces it by approximately 5.0\% at the largest reference
budget. This complements the
fixed-detector-budget comparisons for widefield correlation microscopy
of Vasquez-Lozano \emph{et al.}~\cite{vasquezlozano2025quantifying}.
The useful allocation of additional detectors in a fibre imager thus
depends critically on the ability to retain correlations between
spatial channels.

Coincidence processing at the excitation rate, optical losses and
emitter brightness determine how much of this information can be used
in practice. The model assumes independent single-photon emitters,
known Gaussian coupling and ideal timing and detection. Background,
channel efficiencies, splitter loss, dead time, afterpulsing, timing
jitter and brightness stability will also affect performance.
Measured core responses and detector efficiencies can be incorporated
in the event probabilities, allowing the spatial sampling and HBT
allocation to be optimised for a particular fibre bundle and
acquisition time.

\section*{Acknowledgements} The authors would like to thank Sophie Shermer for useful conversations.

\section*{Funding} This work was funded in part by the US Air Force Office of Scientific Research (FA9550-20-1-0276).

\section*{Data availability}
The data underlying the results and the MATLAB scripts
used to generate them may be obtained from the authors
upon reasonable request.  Figures and code were developed in conjunction with ChatGPT (OpenAI).

\section*{Disclosures}
The authors declare no conflicts of interest.

\bibliography{references}

@article{sigal2018visualizing,
  author={Sigal, Yaron M. and Zhou, Ruobo and Zhuang, Xiaowei},
  title={Visualizing and discovering cellular structures with super-resolution microscopy},
  journal={Science}, volume={361}, number={6405}, pages={880--887}, year={2018}
}

@article{hemmer2012universal,
  author={Hemmer, Philip R. and Zapata, T.},
  title={The universal scaling laws that determine the achievable resolution in different schemes for super-resolution imaging},
  journal={Journal of Optics}, volume={14}, number={8}, pages={083002}, year={2012}
}

@article{icha2017phototoxicity,
  author={Icha, Jaroslav and Weber, Michael and Waters, Jennifer C. and Norden, Caren},
  title={Phototoxicity in live fluorescence microscopy, and how to avoid it},
  journal={BioEssays}, volume={39}, number={8}, pages={1700003}, year={2017}
}

@incollection{tinevez2012quantitative,
  author={Tinevez, Jean-Yves and Dragavon, Joe and Baba-Aissa, Lamya and Roux, Pascal and Perret, Emmanuelle and Canivet, Astrid and Galy, Vincent and Shorte, Spencer},
  title={A quantitative method for measuring phototoxicity of a live cell imaging microscope},
  booktitle={Methods in Enzymology}, publisher={Academic Press}, volume={506}, pages={291--309}, year={2012}, doi={10.1016/B978-0-12-391856-7.00039-1}
}

@article{worboys2020,
  title = {Quantum multilateration: Subdiffraction emitter pair localization via three spatially separate Hanbury Brown and Twiss measurements},
  author = {Worboys, Josef G. and Drumm, Daniel W. and Greentree, Andrew D.},
  journal = {Phys. Rev. A},
  volume = {101},
  issue = {1},
  pages = {013810},
  numpages = {10},
  year = {2020},
  month = {Jan},
  publisher = {American Physical Society},
  doi = {10.1103/PhysRevA.101.013810},
  url = {https://link.aps.org/doi/10.1103/PhysRevA.101.013810}
}

@article{li2024localising,
  author={Li, Shuo and Li, Wenchao and Sun, Qiang and Moran, Bill and Brown, Timothy C. and Gibson, Brant C. and Greentree, Andrew D.},
  title={Localising two sub-diffraction emitters in 3D using quantum correlation microscopy},
  journal={New Journal of Physics}, volume={26}, number={3}, pages={033036}, year={2024}
}

@article{brown1956correlation,
  author={Hanbury Brown, R. and Twiss, R. Q.},
  title={Correlation between photons in two coherent beams of light},
  journal={Nature}, volume={177}, number={4497}, pages={27--29}, year={1956}
}

@article{muller2010ism,
  author={M{\"u}ller, Claus B. and Enderlein, J{\"o}rg}, title={Image Scanning Microscopy}, journal={Physical Review Letters}, volume={104}, pages={198101}, year={2010}, doi={10.1103/PhysRevLett.104.198101}
}

@article{huff2015airyscan,
  author={Huff, Joseph}, title={The {A}iryscan detector from {ZEISS}: confocal imaging with improved signal-to-noise ratio and super-resolution}, journal={Nature Methods}, volume={12}, pages={i--ii}, year={2015}, doi={10.1038/nmeth.f.388}
}

@article{azuma2015sora,
  author={Azuma, Takuya and Kei, Takayuki}, title={Super-resolution spinning-disk confocal microscopy using optical photon reassignment}, journal={Optics Express}, volume={23}, number={11}, pages={15003--15011}, year={2015}, doi={10.1364/OE.23.015003}
}

@article{castello2019spadism,
  author={Castello, Marco and Tortarolo, Giorgio and Buttafava, Mauro and Deguchi, Takahiro and Villa, Federica and Koho, Sami and Pesce, Luca and Oneto, Michele and Pelicci, Simone and Lanzan{\`o}, Luca and Bianchini, Paolo and Sheppard, Colin J. R. and Diaspro, Alberto and Tosi, Alberto and Vicidomini, Giuseppe},
  title={A robust and versatile platform for image scanning microscopy enabling super-resolution FLIM}, journal={Nature Methods}, volume={16}, pages={175--178}, year={2019}, doi={10.1038/s41592-018-0291-9}
}

@article{israel2017quantum,
  author={Israel, Yonatan and Tenne, Ron and Oron, Dan and Silberberg, Yaron}, title={Quantum correlation enhanced super-resolution localization microscopy enabled by a fibre bundle camera}, journal={Nature Communications}, volume={8}, pages={14786}, year={2017}, doi={10.1038/ncomms14786}
}

@article{tenne2019super,
  author={Tenne, Ron and Rossman, Uri and Rephael, Batel and Israel, Yonatan and Krupinski-Ptaszek, Alexander and Lapkiewicz, Radek and Silberberg, Yaron and Oron, Dan}, title={Super-resolution enhancement by quantum image scanning microscopy}, journal={Nature Photonics}, volume={13}, number={2}, pages={116--122}, year={2019}, doi={10.1038/s41566-018-0324-z}
}

@article{rossman2021csparcom,
  author={Rossman, Uri and Dadosh, Tali and Eldar, Yonina C. and Oron, Dan}, title={{cSPARCOM}: multi-detector reconstruction by confocal super-resolution correlation microscopy}, journal={Optics Express}, volume={29}, number={9}, pages={12772--12786}, year={2021}
}

@article{lubin2022photon,
  author={Lubin, Gur and Oron, Dan and Rossman, Uri and Tenne, Ron and Yallapragada, Venkata Jayasurya}, title={Photon correlations in spectroscopy and microscopy}, journal={ACS Photonics}, volume={9}, number={9}, pages={2891--2904}, year={2022}, doi={10.1021/acsphotonics.2c00817}
}

@article{shin2017compressive,
  author={Shin, J. and Bosworth, B. T. and Foster, M. A.}, title={Compressive fluorescence imaging using a multi-core fiber and spatially dependent scattering}, journal={Optics Letters}, volume={42}, number={1}, pages={109--112}, year={2017}, doi={10.1364/OL.42.000109}
}

@article{herman2020time,
  author={Herman, O. and Wagner, O. and Shabairou, N. and Zalevsky, Z.}, title={Time multiplexed super resolution of multicore fiber endoscope using multimode fiber illumination patterns}, journal={Optical Fiber Technology}, volume={54}, pages={102122}, year={2020}, doi={10.1016/j.yofte.2019.102122}
}

@article{li2022counting,
  author={Li, Shuo and Li, Wenchao and Yakovlev, Vladislav V. and Kealy, Allison and Greentree, Andrew D.}, title={En route to nanoscopic quantum optical imaging: counting emitters with photon-number-resolving detectors}, journal={Optics Express}, volume={30}, number={8}, pages={12495--12509}, year={2022}, doi={10.1364/OE.454412}
}

@article{li2023estimation,
  author={Li, Wenchao and Li, Shuo and Brown, Timothy C. and Sun, Qiang and Wang, Xuezhi and Yakovlev, Vladislav V. and Kealy, Allison and Moran, Bill and Greentree, Andrew D.}, title={Estimation of the number of single-photon emitters for multiple fluorophores with the same spectral signature}, journal={AVS Quantum Science}, volume={5}, number={4}, pages={041401}, year={2023}, doi={10.1116/5.0162501}
}

@article{virtanen2020scipy,
  author={Virtanen, Pauli and others}, title={{S}ci{P}y 1.0: fundamental algorithms for scientific computing in {P}ython}, journal={Nature Methods}, volume={17}, pages={261--272}, year={2020}, doi={10.1038/s41592-019-0686-2}
}

@article{stallinga2010accuracy,
  author={Stallinga, Sjoerd and Rieger, Bernd},
  title={Accuracy of the Gaussian point spread function model in 2D localization microscopy},
  journal={Optics Express}, volume={18}, number={24}, pages={24461--24476}, year={2010}
}

@article{lubin2019quantum,
  author={Lubin, Gur and Tenne, Ron and Antolovic, Ivan Michel and Charbon, Edoardo and Bruschini, Claudio and Oron, Dan},
  title={Quantum correlation measurement with single photon avalanche diode arrays},
  journal={Optics Express}, volume={27}, number={23}, pages={32863--32882}, year={2019}, doi={10.1364/OE.27.032863}
}

@article{vasquezlozano2025quantifying,
  author  = {Vasquez-Lozano, Jaret J. and Sun, Qiang and Li, Shuo and Greentree, Andrew D.},
  title   = {Quantifying the advantage of photon correlation microscopy using arrays of single-photon detectors},
  journal = {Optics Express},
  volume  = {33},
  number  = {21},
  pages   = {44858--44877},
  year    = {2025},
  doi     = {10.1364/OE.568719}
}

@book{cover2006elements,
  author    = {Cover, Thomas M. and Thomas, Joy A.},
  title     = {Elements of Information Theory},
  edition   = {2},
  publisher = {Wiley-Interscience},
  address   = {Hoboken, NJ},
  year      = {2006},
  doi       = {10.1002/047174882X}
}

@article{schwartz2013superresolution,
    author = {Schwartz, Osip and Levitt, Jonathan M. and Tenne, Ron and Itzhakov, Stella and Deutsch, Zvicka and Oron, Dan},
    title = {Superresolution Microscopy with Quantum Emitters},
    journal = {Nano Letters},
    volume = {13},
    number = {12},
    pages = {5832-5836},
    year = {2013},
    month = {11},
    issn = {1530-6984},
    doi = {10.1021/nl402552m},
    url = {https://doi.org/10.1021/nl402552m},
    eprint = {https://pubs.acs.org/nalefd/article-pdf/13/12/5832/18346385/nl402552m.pdf},
}

@article{hell1995multiphoton,
author = {Hell, Stefan W and Soukka, Jori and Hänninen, Pekka E},
title = {Two- and multiphoton detection as an imaging mode and means of increasing the resolution in far-field light microscopy: A study based on photon-optics},
journal = {Bioimaging},
volume = {3},
number = {2},
pages = {64-69},
doi = {https://doi.org/10.1002/1361-6374(199506)3:2<64::AID-BIO2>3.0.CO;2-O},
url = {https://onlinelibrary.wiley.com/doi/abs/10.1002/1361-6374%28199506%293%3A2%3C64%3A%3AAID-BIO2%3E3.0.CO%3B2-O},
eprint = {https://onlinelibrary.wiley.com/doi/pdf/10.1002/1361-6374%28199506%293%3A2%3C64%3A%3AAID-BIO2%3E3.0.CO%3B2-O},
year = {1995}
}

@article{gattomonticone2014beating,
  title = {Beating the Abbe Diffraction Limit in Confocal Microscopy via Nonclassical Photon Statistics},
  author = {Gatto Monticone, D. and Katamadze, K. and Traina, P. and Moreva, E. and Forneris, J. and Ruo-Berchera, I. and Olivero, P. and Degiovanni, I. P. and Brida, G. and Genovese, M.},
  journal = {Phys. Rev. Lett.},
  volume = {113},
  issue = {14},
  pages = {143602},
  numpages = {5},
  year = {2014},
  month = {Sep},
  publisher = {American Physical Society},
  doi = {10.1103/PhysRevLett.113.143602},
  url = {https://link.aps.org/doi/10.1103/PhysRevLett.113.143602}
}

@article{schwartz2012improved,
  title = {Improved resolution in fluorescence microscopy using quantum correlations},
  author = {Schwartz, O. and Oron, D.},
  journal = {Phys. Rev. A},
  volume = {85},
  issue = {3},
  pages = {033812},
  numpages = {5},
  year = {2012},
  month = {Mar},
  publisher = {American Physical Society},
  doi = {10.1103/PhysRevA.85.033812},
  url = {https://link.aps.org/doi/10.1103/PhysRevA.85.033812}
}

@article{Zhang2007Gaussian,
author = {Bo Zhang and Josiane Zerubia and Jean-Christophe Olivo-Marin},
journal = {Appl. Opt.},
number = {10},
pages = {1819--1829},
publisher = {Optica Publishing Group},
title = {Gaussian approximations of fluorescence microscope point-spread function models},
volume = {46},
month = {Apr},
year = {2007},
url = {https://opg.optica.org/ao/abstract.cfm?URI=ao-46-10-1819},
doi = {10.1364/AO.46.001819},
}

@article{cui2013quantum,
  title = {Quantum Statistical Imaging of Particles without Restriction of the Diffraction Limit},
  author = {Cui, Jin-Ming and Sun, Fang-Wen and Chen, Xiang-Dong and Gong, Zhao-Jun and Guo, Guang-Can},
  journal = {Phys. Rev. Lett.},
  volume = {110},
  issue = {15},
  pages = {153901},
  numpages = {5},
  year = {2013},
  month = {Apr},
  publisher = {American Physical Society},
  doi = {10.1103/PhysRevLett.110.153901},
  url = {https://link.aps.org/doi/10.1103/PhysRevLett.110.153901}
}

@article{classen2017superresolving,
author = {Anton Classen and Joachim von Zanthier and Marlan O. Scully and Girish S. Agarwal},
journal = {Optica},
number = {6},
pages = {580--587},
publisher = {Optica Publishing Group},
title = {Superresolution via structured illumination quantum correlation microscopy},
volume = {4},
month = {Jun},
year = {2017},
url = {https://opg.optica.org/optica/abstract.cfm?URI=optica-4-6-580},
doi = {10.1364/OPTICA.4.000580},
}

@article{Vasquez-Lozano_2024,
doi = {10.1088/1367-2630/ad31d5},
url = {https://doi.org/10.1088/1367-2630/ad31d5},
year = {2024},
month = {apr},
publisher = {IOP Publishing},
volume = {26},
number = {4},
pages = {043001},
author = {Vasquez-Lozano, Jaret J and Li, Shuo and Greentree, Andrew D},
title = {Scanning quantum correlation microscopy with few emitters},
journal = {New Journal of Physics}
}

@article{varin2011overview,
  author  = {Varin, Cristiano and Reid, Nancy and Firth, David},
  title   = {An overview of composite likelihood methods},
  journal = {Statistica Sinica},
  volume  = {21},
  number  = {1},
  pages   = {5--42},
  year    = {2011}
}

@article{elmalem2025multiplexed,
  author = {Elmalem, Shay and Lubin, Gur and Wayne, Michael and Bruschini, Claudio and Charbon, Edoardo and Oron, Dan},
  title = {Massively multiplexed wide-field photon correlation sensing},
  journal = {Optica},
  year = {2025},
  volume = {12},
  number = {4},
  pages = {451--458},
  doi = {10.1364/OPTICA.550498}
}

@article{elmalem2026aberration,
  author = {Elmalem, Shay and Aarav, Shaurya and H{\"u}bler, Allard K. F. and Defienne, Hugo and Oron, Dan},
  title = {Aberration sensing in fluorescence microscopy using quantum correlations},
  journal = {Optica},
  year = {2026},
  volume = {13},
  number = {12},
  pages = {2573--2578},
  doi = {10.1364/OPTICA.614985}
}

@article{seitz2026counting,
  author = {Seitz, Clayton and Evans-Molina, Carmella and Liu, Jing},
  title = {Counting fluorescent emitters with a single photon avalanche diode array},
  journal = {Scientific Reports},
  year = {2026},
  volume = {16},
  pages = {33750},
  doi = {10.1038/s41598-026-66870-x}
}

@article{lupo2020quantumlimits,
  author = {Lupo, Cosmo and Huang, Zixin and Kok, Pieter},
  title = {Quantum limits to incoherent imaging are achieved by linear interferometry},
  journal = {Physical Review Letters},
  year = {2020},
  volume = {124},
  number = {8},
  pages = {080503},
  doi = {10.1103/PhysRevLett.124.080503}
}

\end{document}